\documentclass[preprint,
superscriptaddress,
amsmath,amssymb,aps,showkeys,showpacs,
twoside,final,secnumarabic,%raggedbottom,
nofootinbib]{revtex4-2}

\usepackage[paperwidth=205mm,paperheight=290mm,top=17mm,bottom=25mm,
inner=17mm,outer=17mm,
twoside]{geometry}

\usepackage{cmap} % Улучшенный поиск %русских слов в~полученном pdf-файле
\usepackage[T1,T2A]{fontenc}
\usepackage[utf8]{inputenc}
\usepackage[russian,english]{babel}
\usepackage{color}
\usepackage{graphicx}% Include figure files
\usepackage{dcolumn}% Align table columns on decimal point
\usepackage{bm} % bold math
\usepackage[unicode=true,colorlinks=true,linkcolor=magenta, urlcolor=blue, citecolor = blue,breaklinks]{hyperref}
\usepackage{multirow}
\usepackage{url}
\usepackage{breakurl}
\DeclareGraphicsExtensions{.eps,.png,.pdf}

\newcount\issue
\newcount\Vol
\newcount\numb
\usepackage{fancyhdr} %this packages %provides fancy up and bottom of page
\def\Vol{\textbf{80}}
\def\numb{x}
\begin{document}

% Conference-program/report number supplied by the author.
\def\numb{36}

\hypersetup{
  pdftitle={Towards Foundation Models for HEP: Learning Universal Top-Quark Event Representations},
  pdfauthor={A. Zaborenko, E. Abasov, L. Dudko, A. Markina, M. Perfilov, P. Volkov, G. Vorotnikov},
  pdfkeywords={foundation models, high-energy physics, top quark, DETR, event representation}
}

\title{Machine Learning in Fundamental Physics \texorpdfstring{\\[20pt]}{ }
Towards Foundation Models for HEP: Learning Universal Top-Quark Event Representations}

\def\addressa{Skobeltsyn Institute of Nuclear Physics, Lomonosov Moscow State University (SINP MSU), Moscow, Russia}

\author{\firstname{A.}~\surname{Zaborenko}}
\email[E-mail: ]{adzab2000@gmail.com}
\affiliation{\addressa}
\author{\firstname{E.}~\surname{Abasov}}
\affiliation{\addressa}
\author{\firstname{L.}~\surname{Dudko}}
\affiliation{\addressa}
\author{\firstname{A.}~\surname{Markina}}
\affiliation{\addressa}
\author{\firstname{M.}~\surname{Perfilov}}
\affiliation{\addressa}
\author{\firstname{P.}~\surname{Volkov}}
\affiliation{\addressa}
\author{\firstname{G.}~\surname{Vorotnikov}}
\affiliation{\addressa}

\received{xx.xx.2026}
\revised{xx.xx.2026}
\accepted{xx.xx.2026}

\newcommand{\abstractbalance}{\footnotesize\baselineskip=15pt}

\begin{abstract}
\abstractbalance
Top quark analyses often reconstruct the same particles and decay chains, yet
train separate neural networks for different final states. We study shared
event pretraining and its use in classifying single top quark production
through flavour-changing neutral currents. Pretraining uses simulated
proton-proton collisions at $\sqrt{s}=13$~TeV from CMS Open Data for the later
2016 period, with one to four top quarks per event. A multilayer perceptron
(MLP) and a detection transformer (DETR) predict generator-level particle
kinematics and properties, decay relations, and event-level quantities. On a
common validation sample, both complete setups classify top quarks in occupied
target slots with accuracies above 0.81, but their assigned-only accuracies for
jets from hadronic $W$ decays remain below 0.14. Top quark energy correlations
range from 0.54 to 0.65, while correlations for a transverse mass formed from
generator-level $W$ daughters are 0.23--0.24. These results come from setups
with different training procedures. In a separate study with matched
pretraining objectives and budgets, pretrained MLP and DETR variants each
achieve a higher mean validation area under the receiver operating
characteristic curve (AUC) than the same architecture trained from scratch
across three seeds.
\end{abstract}

\par

\maketitle
\thispagestyle{fancy}
\newpage

\renewcommand{\topfraction}{0.95}
\renewcommand{\bottomfraction}{0.85}
\renewcommand{\textfraction}{0.05}
\renewcommand{\floatpagefraction}{0.85}
\setlength{\textfloatsep}{6pt plus 2pt minus 2pt}
\setlength{\floatsep}{6pt plus 2pt minus 2pt}
\setlength{\intextsep}{6pt plus 2pt minus 2pt}
\setlength{\abovecaptionskip}{2pt}
\setlength{\belowcaptionskip}{1pt}
\setlength{\abovedisplayskip}{6pt plus 2pt minus 2pt}
\setlength{\belowdisplayskip}{6pt plus 2pt minus 2pt}
\setlength{\abovedisplayshortskip}{3pt plus 1pt}
\setlength{\belowdisplayshortskip}{4pt plus 2pt minus 1pt}

\makeatletter
\def\section{\@startsection{section}{1}{\z@}%
  {0.30cm \@plus1ex \@minus .2ex}{0.24cm}{\normalfont\small\bfseries}}
\def\subsection{\@startsection{subsection}{2}{\z@}%
  {0.30cm \@plus1ex \@minus .2ex}{0.24cm}{\normalfont\small\bfseries}}
\makeatother

\section{Introduction}\label{sec:introduction}
Top quarks decay before hadronization, with a measured width of
$\Gamma_t=1.42^{+0.19}_{-0.15}$~GeV~\cite{1,2}. Their simulated decays provide
generator-level particle kinematics and decay relations that can serve as training labels.
Analyses of events with one to four top quarks and searches for flavour-changing neutral
currents (FCNCs) reconstruct many of the same particles and relations~\cite{3,4,5,6,7,8,9,10,11}.
Separate networks are commonly trained for individual final states~\cite{12}.
This raises the question of whether a representation learned through shared
reconstruction pretraining can serve later analyses.

A foundation model is a base model trained on broad data and adapted to
downstream tasks~\cite{13}. We examine this approach for top quark events
without claiming a general high-energy-physics model. Related work includes
pretraining on individual jets~\cite{14,15} and learning an event-level
representation for particle flow~\cite{16}.

Reconstructing a complete event requires handling detector objects whose number
and order vary, as well as matching jets to parent partons, a task studied with
neural networks~\cite{17}. Likelihood-based fits also address jet assignment
in top quark pair decays~\cite{18}, while other networks combine assignment
with regression and classification~\cite{19,20}. In leptonic $W$ decays, the
neutrino is not measured directly, so its properties must be inferred from
visible particles and missing transverse momentum~\cite{21}.
These reconstruction needs motivate the four pretraining objectives defined in
Sec.~\ref{sec:objectives}.

A flat multilayer perceptron (MLP) uses a fixed vector, whereas a detection transformer
(DETR) encodes object groups and uses learned queries for top quarks and $W$
bosons~\cite{22}.
Abasov et al. study collider events with a Lorentz-equivariant multivector
model of the Lorentz Geometric Algebra Transformer (L-GATr) type~\cite{23}.
It may improve event representations, but is not evaluated here.

We pretrain existing MLP and DETR architectures on the same detector information
and four reconstruction objectives for events with one to four top quarks. A
separate study then uses variants pretrained with a matched objective and budget
for FCNC classification. Section~\ref{sec:downstream} compares each variant
with the same architecture trained from scratch and with a classifier using the
raw detector input. On the studied validation sample, each pretrained variant
has a higher mean area under the receiver operating characteristic curve (AUC)
than its scratch counterpart.

\section{Data and event generation}\label{sec:dataset}
Pretraining uses simulated proton-proton collisions at $\sqrt{s}=13$~TeV from CMS 2016
post-VFP Open Data (the later 2016 period), reconstructed with the standard CMS software.
Five samples cover production of one to four
top quarks, with separate three-top samples containing a jet or a $W$ boson.
Table~\ref{tab:dataset} identifies their generator chains~\cite{24,25,26,27}.

Events must pass one of the single-muon triggers \texttt{HLT\_IsoMu24} or
\texttt{HLT\_IsoTkMu24}~\cite{28}.  They must also contain at least one isolated charged lepton
with $p_T > 20$~GeV and pseudorapidity $|\eta| < 2.4$ that passes tight identification
and isolation.  Electrons with $1.4442 < |\eta| < 1.566$ are excluded.

The jet selection requires at least two reconstructed jets with $p_T > 20$~GeV and
$|\eta| < 4.7$.  At least two jets must also have $p_T > 30$~GeV.  Both jet identification and pileup identification are
applied, with pileup identification omitted above 50~GeV.  Jets with an angular separation
$\Delta R < 0.4$ from the selected lepton are removed.  No requirement on a jet identified as
originating from a bottom quark is applied.

% \squeezetable is grouped so that it applies to this float only: the macro
% redefines \table@hook, which would otherwise stay \scriptsize for every later table.
\begingroup\squeezetable
\begin{table}[htbp]
\caption{The five simulated samples, their generator chains, and event counts at successive
preparation stages.  Entries are rounded independently, so a column need not add up to its total.}
\label{tab:dataset}
\begin{ruledtabular}
\begin{tabular}{lccccc}
Process & Generator chain & top quarks & Simulated, $10^3$ & Selected, $10^3$ & Used for pretraining, $10^3$\\
\hline
single top quark, $t$ channel & \shortstack[l]{POWHEG + MadSpin\\+ PYTHIA8} & 1 & 17\,838 & 3084 & 872\\
top quark pair, dileptonic & POWHEG + PYTHIA8 & 2 & 3785 & 2757 & 1005\\
three top quarks and a jet & \shortstack[l]{MG5\_aMC@NLO\\+ PYTHIA8} & 3 & 160 & 80 & 26\\
three top quarks and a $W$ boson & \shortstack[l]{MG5\_aMC@NLO\\+ PYTHIA8} & 3 & 29 & 17 & 6\\
four top quarks & \shortstack[l]{MG5\_aMC@NLO\\+ PYTHIA8} & 4 & 3036 & 1819 & 567\\
\hline
Total & & & 24\,848 & 7757 & 2475\\
\end{tabular}
\end{ruledtabular}
\end{table}\endgroup

About 7.8 million simulated events pass this selection. Of these, about
2.5 million have a complete decay configuration matched to reconstructed
objects and are available for pretraining. Training batches draw fixed fractions
from the five processes, giving rare three-top events a larger share than their
physical production rates would imply.

Each event has 130 values: two for missing transverse momentum and eight per object slot
(four lepton and twelve jet slots). Seven values are kinematic, and one encodes object type.
Before normalization, an unused slot has seven NaNs (undefined values) and an identification value
of zero. All 130 coordinates, including the identification value, undergo per-coordinate
standardization. NaNs then become zero in the model input.

\section{Pretraining objectives}\label{sec:objectives}
The shared pretraining task uses reconstructed detector objects as a common input
to reconstruct a simulated generator-level particle configuration. The four
objectives are optimized jointly on the same events.
\begin{itemize}
\item \emph{Particle kinematics.} It predicts generator-level momenta and energies for leptons,
neutrinos, jets, top quarks, and $W$ bosons.

\item \emph{Particle classification.} It predicts the particle type, charge, and occupancy of each
output position, identifying the particles represented by the predicted kinematics.

\item \emph{Decay-chain assignment.} It predicts six parent--daughter relations:
$t\to W$, $t\to b$, $W\to\ell$, $W\to\nu$, and the two jet outputs of a hadronic $W$
decay, thereby reconstructing the decay chain.  The two jets are interchangeable, so either
ordering is accepted.

\item \emph{Event-level quantities.} It predicts 51 event-level quantities, including momentum
sums, invariant masses, and angular separations, providing information commonly used in top quark
analyses. Two simulation-only regression targets encode approximate lepton--$b$-jet
top-decay matching. For each of the first two leptons, the available sample-preparation code
selects the $b$ jet with the largest lepton--$b$-jet invariant mass. A momentum-matching criterion
assigns 1 when the pair agrees with generator-level decay products of one top quark within
finite tolerances, and 0 if either required object is missing or the criterion is not met.
The revision of this code used for the archived sample is not identified.
\end{itemize}

\section{Architectures and loss functions}\label{sec:architectures}
\begin{figure}[t]
\centering
\includegraphics[width=\textwidth]{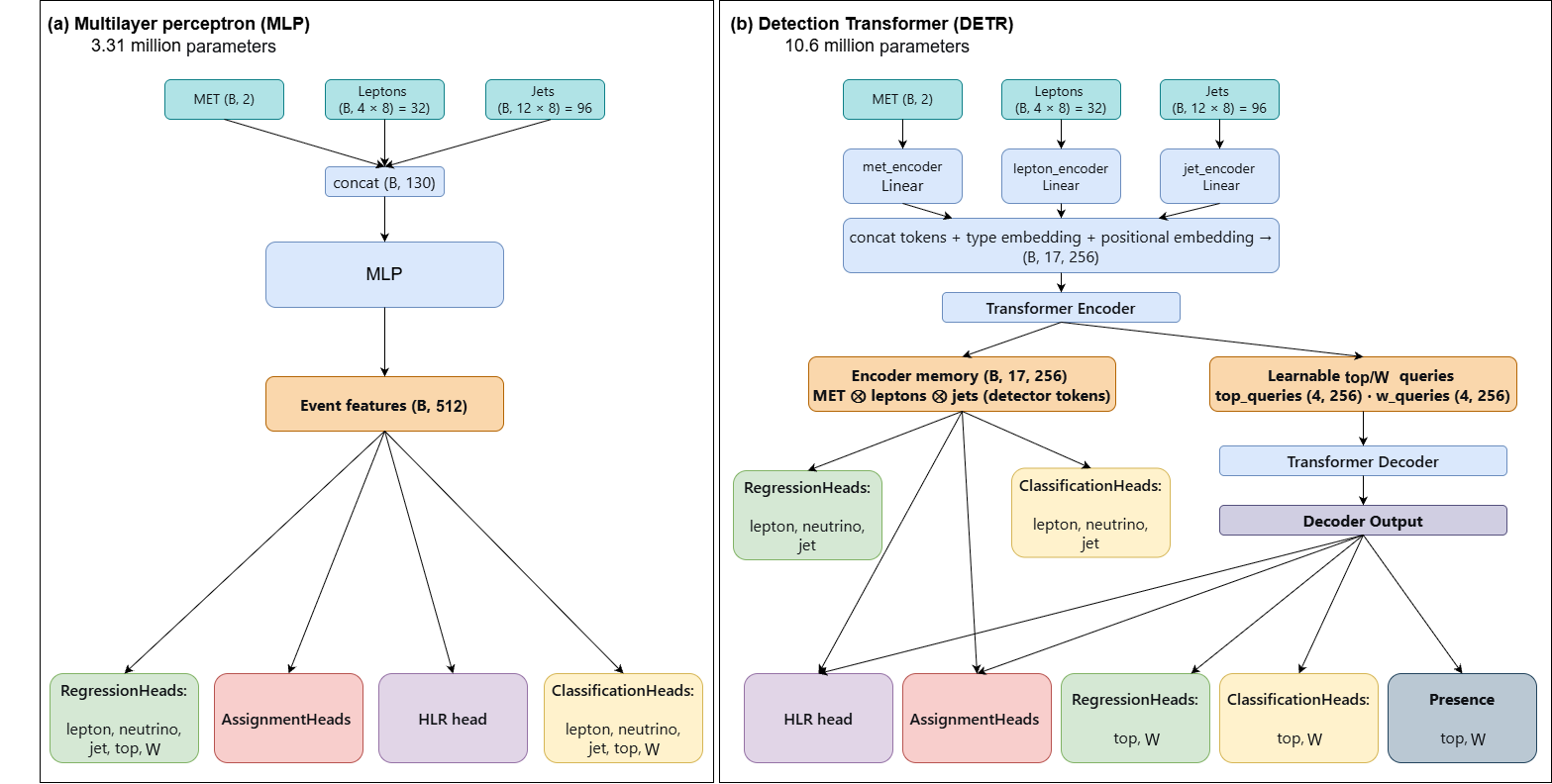}
\caption{Architecture diagrams for the two pretraining models. $B$ denotes batch size, MET
denotes missing transverse momentum, and HLR denotes high-level regression of the 51
event-level quantities. The DETR
presence output indicates whether a top quark or $W$ boson query matches a target particle.}
\label{fig:architecture-schematics}
\vspace{4pt}
\end{figure}

Figure~\ref{fig:architecture-schematics} traces the common detector input through the two
pretraining models.  The MLP flattens the 130 input values defined in Sec.~\ref{sec:dataset} into
one vector.  Four residual blocks of 512 units each transform that vector, and separate output
layers predict the four target groups from Sec.~\ref{sec:objectives}.  The MLP has 3.31 million
trainable parameters.

The DETR setup groups the same 130 input values into 17 tokens: one for missing transverse
momentum, four lepton slots, and twelve jet slots. Its four-layer transformer encoder exchanges
information across these tokens~\cite{29}. A four-layer decoder then uses eight learned
queries: four for top quark candidates and four for $W$ boson candidates. A
presence output indicates whether each query corresponds to a target particle~\cite{22}.
Lepton, neutrino, and jet properties are predicted from input-group tokens, whereas top quark and
$W$ boson properties are predicted from decoder queries.

Five of the six decay-relation outputs pair a decoder query with an input-group
token. The $t\to W$ output instead pairs top quark and $W$ boson queries. The HLR
head predicts the 51 event-level quantities from an attention-pooled summary of
encoded input tokens and decoder outputs. The resulting DETR model has 10.60
million trainable parameters.

Because the DETR queries have no prescribed order, training keeps the detector inputs in their
original slot order and matches generator-level top quark and $W$ boson targets to decoder queries.
Among all $4!$ possibilities, the loss first selects the $W$ permutation with the lowest
classification, regression, and decay-relation cost. It then remaps the top-to-$W$ targets to the
selected $W$ slots and chooses the top permutation using the corresponding cost for top outputs.
This set matching follows Ref.~\cite{22}, and four slots of each type make exact enumeration
feasible without a separate assignment algorithm~\cite{30}.

For both models, transverse momenta and energies in the regression targets are stored
logarithmically and converted back before evaluation.
The MLP predicts seven kinematic components for each particle, with mean-squared error evaluated
only for targets that exist. Particle classes and decay relations use cross entropy, whereas
the event-level quantities use mean-squared error. Learned log variances $s_k$ weight these four
task losses~\cite{31},
\begin{equation*}
 \mathcal{L}_{\rm MLP}=\sum_{k\in\{\mathrm{reg,cls,asg,HLR}\}}
 \left(e^{-s_k}\mathcal{L}_k+s_k\right).
\end{equation*}
DETR instead predicts $(p_T,\eta,\sin\phi,\cos\phi,E)$, applying a Huber loss~\cite{32} with
$\delta=1$ to $p_T$ and mean-squared error to the remaining components. The sine and cosine
parameterization keeps the angular loss continuous across $\phi=\pm\pi$. Because no-match
outputs dominate, particle classes and decay relations use a focal loss with $\gamma=2$~\cite{33}.
The DETR loss combines the four target groups with fixed weights of 1:1:2:5 and includes the
presence loss in the decay-relation group.
\begin{equation*}
 \mathcal{L}_{\rm DETR}=\mathcal{L}_{\rm reg}+\mathcal{L}_{\rm cls}
 +2(\mathcal{L}_{\rm asg}+\mathcal{L}_{\rm presence})+5\mathcal{L}_{\rm HLR}
 +\mathcal{L}_{\rm aux}+\mathcal{L}_{\rm DN}.
\end{equation*}
In the decoder, $\mathcal{L}_{\rm aux}$ supervises three
intermediate layers with geometric weights $0.5^3$, $0.5^2$, and $0.5$~\cite{22}, while
$\mathcal{L}_{\rm DN}$ adds queries with Gaussian-perturbed targets (standard deviation
0.3)~\cite{34}.

\section{Training procedure}\label{sec:training}
Both models use AdamW, batches of 1024 events, weight decay of $10^{-4}$, gradient-norm clipping
at 1, and the same fixed random seed, 2025.  Their remaining training settings differ and are
summarized in Table~\ref{tab:training}.  The optimizer and learning-rate schedules were specified
before evaluation, but no common hyperparameter search was performed.

% \squeezetable is grouped so that it applies to this float only: the macro
% redefines \table@hook, which would otherwise stay \scriptsize for every later table.
\begingroup\squeezetable
\begin{table}[htbp]
\caption{Training settings that differ between the two evaluated setups. Shared settings are given
in the text.}
\label{tab:training}
\begin{ruledtabular}
\begin{tabular}{lcc}
 & MLP & DETR\\
\hline
Schedule & one-cycle cosine & warm-up and cosine decay\\
Warm-up & $15\,690$ steps, from $3\times10^{-5}$ & $21\,966$ steps, from 0\\
Peak learning rate & $3\times10^{-4}$ & $3\times10^{-4}$\\
Final learning rate & $3\times10^{-7}$ & $3\times10^{-6}$\\
Task weighting & learned log variances & fixed, 1:1:2:5\\
Selected checkpoint & epoch 6, step $18\,828$ & epoch 4, step $12\,552$\\
\end{tabular}
\end{ruledtabular}
\end{table}\endgroup

Each process group was divided into training and validation partitions.
Validation events were excluded from gradient updates and used to select the
checkpoint with the lowest validation loss in each run. This rule selected
different epochs for the two setups (Table~\ref{tab:training}). The limits of
their comparison are discussed in Sec.~\ref{sec:limitations}.

\section{Pretraining results for the two training setups}\label{sec:pretraining-results}
The MLP and DETR setups were evaluated with the same program on the validation
sample used to select their checkpoints. The comparison therefore describes
performance on a common sample rather than an independent test. The sample has
$100\,000$ entries but about $81\,000$ distinct simulated events because the
data loader repeats some three-top events.

\subsection{Particle classification}
Table~\ref{tab:classification} reports accuracy both over all four target slots per event and
over non-empty slots containing a target particle.  Overall accuracy includes empty slots, for
which the correct prediction is the no-particle class.  The DETR setup has the higher point
estimate for top quark and lepton classification. The gaps in overall accuracy
are about 0.045 and 0.009, respectively.

% \squeezetable is grouped so that it applies to this float only: the macro
% redefines \table@hook, which would otherwise stay \scriptsize for every later table.
\begingroup\squeezetable\par
\begin{table}[htbp]
\caption{Particle-classification accuracy $\pm$ nominal binomial standard uncertainty on
$100\,000$ entries from about $81\,000$ distinct simulated events. The listed $N$
values are reconstructed slot counts used for the nominal uncertainties.
Overall accuracy includes the no-particle
class; ``non-empty'' excludes it.}
\label{tab:classification}
\begin{ruledtabular}
\begin{tabular}{lccc}
 & $N$ & MLP & DETR\\
\hline
top quark accuracy & $400\,000$ & $0.7761 \pm 0.0007$ & $0.8208 \pm 0.0006$\\
top quark, non-empty & $249\,984$ & $0.8165 \pm 0.0008$ & $0.8575 \pm 0.0007$\\
lepton accuracy & $400\,000$ & $0.8564 \pm 0.0006$ & $0.8655 \pm 0.0005$\\
lepton, non-empty & $150\,694$ & $0.6750 \pm 0.0012$ & $0.6853 \pm 0.0012$\\
\end{tabular}
\end{ruledtabular}
\end{table}\endgroup

\subsection{Decay-chain assignment}
Table~\ref{tab:assignment} reports accuracy over all slots, including the
no-match class, and over slots with an assigned daughter. DETR has higher point
estimates by both measures for $t\to W$, $t\to b$, $W\to\ell$, and $W\to\nu$.
For assigned daughters, its gaps over MLP for $t\to W$ and $W\to\ell$ are each
about 0.23. In the two hadronic $W\to j$ channels, MLP has higher overall
accuracy, but DETR has higher assigned-only accuracy. Fewer than one quarter of
these slots have an assigned daughter, so predicting no match strongly affects
the overall measure. Both setups have low assigned-only accuracy for these
channels. These values describe individual daughter predictions and are not
compared numerically with the likelihood-based kinematic fit of Ref.~\cite{18}.

% \squeezetable is grouped so that it applies to this float only: the macro
% redefines \table@hook, which would otherwise stay \scriptsize for every later table.
\begingroup\squeezetable\par
\begin{table}[htbp]
\caption{Decay-chain assignment accuracy $\pm$ nominal binomial standard uncertainty
on the same $100\,000$-entry sample as Table~\ref{tab:classification}.
Nominal uncertainties use the listed reconstructed $N$ values. For assigned-only
$W\to j_2$, both $68\,008$ and $102\,012$ reproduce the retained accuracy ratios;
the historical denominator remains unknown. The two $W\to j$ daughters are unordered.}
\label{tab:assignment}
\begin{ruledtabular}
\begin{tabular}{lccc}
Channel and subset & $N$ & MLP & DETR\\
\hline
$t\to W$, overall & $400\,000$ & $0.5454 \pm 0.0008$ & $0.7012 \pm 0.0007$\\
$t\to W$, assigned only & $249\,984$ & $0.4476 \pm 0.0010$ & $0.6772 \pm 0.0009$\\
$t\to b$, overall & $400\,000$ & $0.4306 \pm 0.0008$ & $0.4701 \pm 0.0008$\\
$t\to b$, assigned only & $249\,984$ & $0.2567 \pm 0.0009$ & $0.2904 \pm 0.0009$\\
$W\to\ell$, overall & $400\,000$ & $0.7352 \pm 0.0007$ & $0.7975 \pm 0.0006$\\
$W\to\ell$, assigned only & $150\,694$ & $0.5232 \pm 0.0013$ & $0.7508 \pm 0.0011$\\
$W\to\nu$, overall & $400\,000$ & $0.6854 \pm 0.0007$ & $0.7485 \pm 0.0007$\\
$W\to\nu$, assigned only & $150\,694$ & $0.3913 \pm 0.0013$ & $0.4931 \pm 0.0013$\\
$W\to j_1$, overall & $400\,000$ & $0.7501 \pm 0.0007$ & $0.6332 \pm 0.0008$\\
$W\to j_1$, assigned only & $98\,650$ & $0.0151 \pm 0.0004$ & $0.1303 \pm 0.0011$\\
$W\to j_2$, overall & $400\,000$ & $0.7409 \pm 0.0007$ & $0.6319 \pm 0.0008$\\
$W\to j_2$, assigned only & $68\,008$ & $0.0195 \pm 0.0005$ & $0.0946 \pm 0.0011$\\
\end{tabular}
\end{ruledtabular}
\end{table}\endgroup

\pagebreak[4]
\subsection{Kinematic regression}
Neither complete setup leads on every kinematic measure
(Table~\ref{tab:regression}). DETR has the higher top quark energy correlation,
0.6472 versus 0.5395, and higher azimuth correlations for both the top quark
and $W$ boson. MLP has the higher top quark transverse-momentum correlation.
Both models must infer longitudinal neutrino information that is absent from
the input, but this alone does not explain their relative performance. The archived values are point estimates. Table~\ref{tab:source-cluster} gives paired
intervals for correlations and normalized root-mean-square errors from the recovered
sample.

% \squeezetable is grouped so that it applies to this float only: the macro
% redefines \table@hook, which would otherwise stay \scriptsize for every later table.
\begingroup\squeezetable\par
\begin{table}[htbp]
\caption{Kinematic regression on the same $100\,000$-entry sample as
Table~\ref{tab:classification}.  Upper block: correlation and
normalized root-mean-square error (NRMSE), calculated as the root-mean-square error
(RMSE) divided by the target standard deviation (SD) given in the second column.
Lower block: for the azimuth, the correlation of $\sin\phi$ and the RMSE of $\phi$
in radians.}
\label{tab:regression}
\begin{ruledtabular}
\begin{tabular}{lccccc}
 & & \multicolumn{2}{c}{correlation} & \multicolumn{2}{c}{NRMSE}\\
Quantity & target SD & MLP & DETR & MLP & DETR\\
\hline
$p_T(t)$ & 130.6 GeV & 0.6962 & 0.6619 & 0.7488 & 0.7919\\
$E(t)$ & 308.4 GeV & 0.5395 & 0.6472 & 0.8555 & 0.7936\\
$p_T(W)$ & 98.0 GeV & 0.6391 & 0.5352 & 0.8032 & 0.8777\\
$E(W)$ & 232.2 GeV & 0.4972 & 0.5604 & 0.8834 & 0.8520\\
\hline
 & & \multicolumn{2}{c}{correlation of $\sin\phi$} & \multicolumn{2}{c}{RMSE, rad}\\
$\phi(t)$ & & 0.4146 & 0.5440 & 1.6033 & 1.1882\\
$\phi(W)$ & & 0.4868 & 0.6288 & 1.5576 & 1.0535\\
\end{tabular}
\end{ruledtabular}
\end{table}\endgroup

\pagebreak[4]
\subsection{Event-level observables}
\begin{figure}[htbp]
\centering
\includegraphics[width=0.70\linewidth]{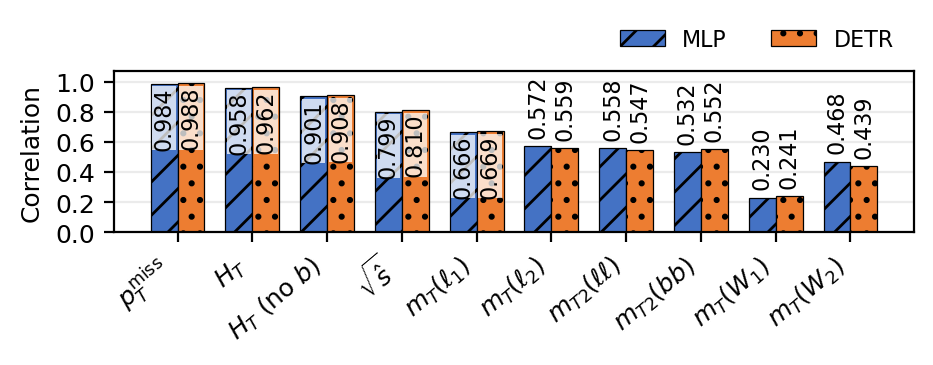}
\caption{Event-level observables: Pearson correlation between predictions and targets for the MLP
and DETR. Bars show point estimates with no uncertainty intervals. The plotted $p_T^{\rm miss}$ is
detector-level missing transverse momentum. In the available preparation code, $H_T$ sums
generator-level lepton and jet transverse momenta, while the lepton and $b$-jet transverse-mass
targets use generator-level particles and the summed neutrino transverse momentum.
The indices $\ell_{1,2}$ denote the first two leptons; $W_{1,2}$ are candidates reconstructed
from generator-level daughters and ordered by $p_T$.
$m_T$ and $m_{T2}$ denote single- and two-branch transverse-mass targets, respectively.
The exact archived definitions of the quantity labelled $H_T$ (no $b$) and of
$\sqrt{\hat{s}}$ are not documented.}
\label{fig:hlr}
\end{figure}

The mean Pearson correlation over 51 event-level quantities is 0.5463 for MLP
and 0.5423 for DETR, a difference of about 0.004. In Fig.~\ref{fig:hlr}, both
setups exceed 0.98 for missing transverse momentum, which is already part of
the input. For $m_T(W_1)$, formed from generator-level daughters absent from
the input, the correlations are only 0.23--0.24. The available evaluation
cannot separate the effects of daughter assignment and incomplete neutrino
information on this lower value.

The mean includes two approximate lepton--$b$-jet matching targets recorded as binary
flags (0 or 1).
For the first matching flag, Pearson correlation is 0.4720 for the MLP and 0.4687 for the DETR,
with mean-squared errors of 0.1368 and 0.1378, respectively. For the second flag, the
correlations are 0.3182 and 0.2816, with mean-squared errors of 0.0831 and 0.0895 in the same
model order. Neither metric is a binary classification accuracy.

\subsection{Source-cluster uncertainty in a recovered-sample evaluation}
We separately evaluate the saved complete-model checkpoints on the first
$100\,000$ stored entries of a recovered test cache, representing $81\,272$
source groups on a previously studied benchmark. This is a new evaluation,
not a reconstruction of the historical sample in Tables~\ref{tab:classification}--\ref{tab:regression}.

\pagebreak[4]
Table~\ref{tab:source-cluster} reports DETR minus MLP for 1000 paired bootstrap
resamples of source groups with replacement. Groups are defined by dataset, file,
and tree-entry identifiers; physical-event uniqueness across files is unconfirmed.
Common draws retain every copy and slot for both models and all quantities.
Intervals use the 2.5th and 97.5th percentiles of paired differences. They
condition on fixed predictors and metric definitions, excluding retraining
variation and simultaneous coverage.

\begingroup\squeezetable
\begin{table}[htbp]
\caption{Paired differences in the new recovered-prefix evaluation, DETR minus
MLP, with pointwise 95\% source-cluster percentile intervals in brackets.
Classification uses all positions or non-background positions; assignment uses
all positions or assigned-only positions. Higher accuracy/correlation and
lower NRMSE indicate better reconstruction. The intervals do not apply to the
historical tables.}
\label{tab:source-cluster}
\begin{ruledtabular}
\begin{tabular}{lcc}
Quantity & Overall accuracy & Non-background / assigned-only accuracy\\\hline
Top quarks & $+0.0446\;[+0.0425, +0.0471]$ & $+0.0410\;[+0.0382, +0.0439]$ \\
$W$ bosons & $-0.0085\;[-0.0103, -0.0067]$ & $-0.0087\;[-0.0113, -0.0062]$ \\
Leptons & $+0.0090\;[+0.0081, +0.0100]$ & $+0.0102\;[+0.0082, +0.0124]$ \\
Neutrinos & $+0.0025\;[+0.0014, +0.0036]$ & $-0.0001\;[-0.0026, +0.0023]$ \\
Jets & $+0.0026\;[+0.0020, +0.0033]$ & $-0.0053\;[-0.0062, -0.0043]$ \\
$t\to W$ & $+0.1558\;[+0.1524, +0.1592]$ & $+0.2296\;[+0.2245, +0.2344]$ \\
$t\to b$ & $+0.0395\;[+0.0370, +0.0421]$ & $+0.0337\;[+0.0306, +0.0368]$ \\
$W\to\ell$ & $+0.0623\;[+0.0597, +0.0646]$ & $+0.2276\;[+0.2230, +0.2320]$ \\
$W\to\nu$ & $+0.0631\;[+0.0607, +0.0654]$ & $+0.1019\;[+0.0969, +0.1070]$ \\
$W\to j_1$ & $-0.1170\;[-0.1190, -0.1149]$ & $+0.1151\;[+0.1108, +0.1200]$ \\
$W\to j_2$ & $-0.1090\;[-0.1108, -0.1071]$ & $+0.0751\;[+0.0713, +0.0790]$ \\
\hline Quantity & Correlation & NRMSE\\\hline
Top quark $p_T$ & $+0.1624\;[+0.1567, +0.1676]$ & $-0.2332\;[-0.2397, -0.2264]$ \\
Top quark energy & $+0.1364\;[+0.1305, +0.1422]$ & $-0.0931\;[-0.0973, -0.0891]$ \\
Top quark $\phi$ & $+0.1294\;[+0.1231, +0.1363]$ & $\text{undefined}$ \\
$W$ boson $p_T$ & $+0.2051\;[+0.1986, +0.2111]$ & $-0.2611\;[-0.2685, -0.2536]$ \\
$W$ boson energy & $+0.1758\;[+0.1691, +0.1824]$ & $-0.1140\;[-0.1189, -0.1092]$ \\
$W$ boson $\phi$ & $+0.1420\;[+0.1351, +0.1493]$ & $\text{undefined}$ \\
Mean of 51 HLR correlations & $-0.0039\;[-0.0066, -0.0016]$ & --- \\
\end{tabular}
\end{ruledtabular}
\end{table}\endgroup

Assignment uses the maximum observed class; the new assigned-only $W\to j_2$
denominator, $102\,012$, does not identify the historical denominator. DETR's
inverse uses matched target-slot normalization, making physical regression a
target-matched diagnostic rather than standalone reconstruction or the historical
fixed-slot result. For $\phi$, correlation uses its sine and residuals are wrapped;
NRMSE is undefined.
Other NRMSE values use each resample's population target standard deviation.
All six RMSE differences and the mean HLR correlation difference are negative.
Of 51 HLR differences, 31 are positive and 20 negative; 23
pointwise intervals lie above zero, 15 below, and 13 include zero. The fixed-51
mean is recomputed in each resample, assigning zero to undefined HLR correlations
(target-SD threshold $10^{-9}$); none occurred here.

\section{Downstream FCNC classification}\label{sec:downstream}
\looseness=-1
We next assess reconstruction pretraining in anomalous single top quark
production through flavour-changing neutral currents (FCNCs). These currents are absent
at tree level in the standard model and suppressed by the
Glashow--Iliopoulos--Maiani mechanism~\cite{35}. The corresponding top quark decay
branching fractions are expected to be $10^{-17}$--$10^{-12}$~\cite{36,37}, so an observation
would indicate physics beyond the standard model~\cite{11}. Anomalous $tqg$ single top quark
production includes the $u+g\to t$ and $c+g\to t$ process families~\cite{38,39}. The signal
studied here couples the top quark to a charm quark and a gluon. Published limits on the
related decays are $\mathcal{B}(t\to ug) < 0.61\times10^{-4}$ and
$\mathcal{B}(t\to cg) < 3.7\times10^{-4}$~\cite{11}. The classification target is to distinguish
candidate signal events from standard model backgrounds.
The downstream question is whether pretraining the event representation improves classification,
relative to a scratch model of the same architecture, and how both compare with a raw input
classifier.

The simulated backgrounds, including multijet events produced by the strong interaction, come
from CMS Open Data prepared with the separately documented workflow~\cite{40}. The signal
is generated with CompHEP interfaced to a parton shower~\cite{41}. We require exactly one muon,
two or three jets, and one $b$-tagged jet for both classes. The selected FCNC signal includes a
leptonic top quark decay, a topology also represented in the pretraining sample. The event
selection used in this transfer study differs from that of the published search~\cite{11}.
After this selection, the signal and background samples contain $57\,765$ and
$10\,964\,297$ events, respectively. A deterministic 60:20:20
training-validation-testing split within each sample yields $6\,613\,226$ training events
($34\,659$ signal) and $2\,204\,402$ validation events ($11\,553$ signal). All models receive
the 130-component detector input of Sec.~\ref{sec:dataset}.

The five configurations are pretrained DETR, scratch DETR, pretrained MLP, scratch MLP, and a
raw-input classifier. The four backbone configurations use a newly initialized 256-unit
classification head with a Gaussian error linear unit activation. The raw-input
classifier instead uses two 200-unit layers with scaled exponential linear unit activations.

For the pretrained configurations, the MLP and DETR have similar parameter counts and share a
pretraining loss function and training budget. These matched models differ from the complete
setups evaluated in Sec.~\ref{sec:pretraining-results}. Both use the DETR objective of
Sec.~\ref{sec:architectures} without its last two terms and with fixed task weights 1:1:2:5.
Target assignment for the four $W$ and four top outputs follows the sequential $W$-then-top matching
described in Sec.~\ref{sec:architectures}.
They train for 20 epochs ($62\,760$ optimizer
steps) on the data of Sec.~\ref{sec:dataset}, with batches of 1024 events, AdamW, weight decay
$10^{-4}$, and a peak learning rate of $3\times10^{-4}$ after a 6276-step warm-up from zero,
followed by cosine decay to $3\times10^{-6}$. The number of steps and data passes is matched,
but operations and elapsed time are not. Table~\ref{tab:matched} gives the model-specific
settings.

\begin{table}[htbp]
\caption{Model-specific matched pretraining configurations supplying the downstream backbones.
Shared settings are given in the text.}
\label{tab:matched}
\begin{ruledtabular}
\begin{tabular}{lcc}
 & Matched MLP & Matched DETR\\
\hline
Input view & flat 130-vector & 17 tokens\\
Backbone & four residual blocks & \shortstack[l]{four transformer encoder layers,\\four decoder layers}\\
Object queries & none & \shortstack[l]{four top quark and\\four $W$ boson queries}\\
\shortstack[l]{Width, event vector,\\attention heads} & 512, 512, none & 144, 144, four\\
Auxiliary / denoising losses & not applicable & disabled\\
Parameters & $3\,296\,787$ & $3\,372\,737$\\
\end{tabular}
\end{ruledtabular}
\end{table}

For each architecture, matched pretraining was run with seeds 2025, 2026, and
2027. Each final pretraining checkpoint was then used in a downstream run
paired with a scratch control at the same seed. The pretrained backbone and a
new classification head were fine-tuned together; the scratch control trained
both from random initialization. No frozen-backbone probe was evaluated. All
five configurations completed 10 epochs with the same train-validation split,
batch size of 1024, and AdamW optimizer.
Preliminary validation runs select learning rates of $10^{-4}$ for both pretrained models,
$10^{-3}$ for scratch DETR and raw inputs, and $3\times10^{-4}$ for scratch MLP.

Every event $e$ carries a sample-normalization weight $w_e$ before class balancing, combining
the cross section of its sample, an integrated luminosity of $16\,393$~pb$^{-1}$, and the signed
nominal generator weight normalized to the sum over that sample.
Multijet weights include an approximate factor of 0.2 estimated from the transverse-mass
distribution of reconstructed $W$ candidates. The loss and weighted AUC use $|w_e|$, and training
further equalizes the total signal and background weights.

The effective sample size $N_{\rm eff}=(\sum|w_e|)^2/\sum|w_e|^2$ is only
9219 for the $2\,192\,849$ validation background events, about 0.4\% of their
count, and 9879 for the $11\,553$ signal events. The
background weights vary widely: median $|w_e|$ is 0.033, while the largest
weight among 327 events in the three lowest non-empty transverse-momentum bins
of multijet generation is about 444. We therefore report weighted and
unweighted AUC in Table~\ref{tab:fcnc-validation}. Each checkpoint was selected
by its weighted validation AUC.

% \squeezetable is grouped so that it applies to this float only, and it has to precede the
% float: it redefines \table@hook, which \begin{table} has already used by the time a
% \squeezetable inside the environment is read, so the earlier in-float call left this table at
% body size while every other one was squeezed.
\begingroup\squeezetable
\begin{table}[htbp]
\caption{Best-checkpoint validation AUC for the five primary configurations trained on the full FCNC training partition.
Entries give the mean and sample standard deviation (SD) over seeds 2025, 2026, and 2027.
Weighted AUC uses the absolute pre-balancing sample weights $|w_e|$, and unweighted AUC uses unit weights.
Gain is calculated from unrounded means (pretrained minus scratch control) within each architecture.
Means and gains are rounded independently for display.
The raw-input baseline has no pretrained counterpart.}
\label{tab:fcnc-validation}
\begin{ruledtabular}
\begin{tabular}{lcccc}
 & \multicolumn{2}{c}{Weighted AUC} & \multicolumn{2}{c}{Unweighted AUC}\\
Model and initialization & Mean $\pm$ SD & Gain & Mean $\pm$ SD & Gain \\
\hline
DETR, pretrained & $0.7979\pm0.0035$ & $+0.0802$ & $0.7992\pm0.0024$ & $+0.0417$ \\
DETR, scratch    & $0.7177\pm0.0125$ & --- & $0.7574\pm0.0022$ & --- \\
MLP, pretrained  & $0.7835\pm0.0010$ & $+0.0079$ & $0.7916\pm0.0002$ & $+0.0017$ \\
MLP, scratch     & $0.7756\pm0.0007$ & --- & $0.7899\pm0.0005$ & --- \\
Raw inputs       & $0.7407\pm0.0009$ & --- & $0.7733\pm0.0015$ & --- \\
\end{tabular}
\end{ruledtabular}
\end{table}\endgroup

\pagebreak[4]
Pretrained DETR has the highest mean validation AUC among the five primary
configurations under both weighting schemes. Its weighted gain over scratch
DETR is 0.0802, compared with 0.0079 for MLP; both unweighted gains are also
positive. The weighted AUC varies less across the three seeds for pretrained
than for scratch DETR (SD 0.0035 versus 0.0125), but three seeds do not
establish a difference in variability. Under either weighting scheme, the
raw-input classifier exceeds scratch DETR and falls below the other three
configurations. A separate comparison used the same downstream training and checkpoint selection for
pretrained and randomly initialized backbones within each architecture. At each seed,
both AUC measures were higher with pretraining on validation and test, for both
selected and final checkpoints.

The 15 validation-selected classifiers from the original five configurations are also
evaluated on the separate
FCNC test partition of $2\,204\,434$ events. Table~\ref{tab:fcnc-event-bootstrap}
summarizes their saved AUC values and event-resampling intervals on both
partitions. For each partition, 1000 bootstrap samples are drawn with
replacement, with the same sampled events used for all 15 classifiers.
Weighted AUC retains $|w_e|$ and unweighted AUC uses unit weights; resampling
changes event multiplicities. The 2.5th and 97.5th percentiles give a separate
interval for each saved classifier. These intervals describe event variation
conditional on its trained weights; validation intervals also condition on
checkpoint selection. They do not include the variation from retraining.

\pagebreak[4]
\begingroup\squeezetable
\begin{table}[htbp]
\caption{Descriptive FCNC AUC ranges for the five primary configurations, using
the same best checkpoints as Table~\ref{tab:fcnc-validation}. Seed range gives
the minimum and maximum central AUC over the three seeds. Event envelope gives
the smallest lower and largest upper endpoint of their individual 95\%
event-bootstrap intervals. These displays are not combined confidence
intervals for event and training variation or simultaneous comparison intervals.}
\label{tab:fcnc-event-bootstrap}
\begin{ruledtabular}
\begin{tabular}{lcccc}
 & \multicolumn{2}{c}{Weighted AUC} & \multicolumn{2}{c}{Unweighted AUC}\\
Model and initialization & Seed range & Event envelope & Seed range & Event envelope\\
\hline
\multicolumn{5}{l}{Validation}\\
DETR, pretrained & $[0.7956, 0.8020]$ & $[0.7896, 0.8073]$ & $[0.7975, 0.8019]$ & $[0.7938, 0.8054]$ \\
DETR, scratch & $[0.7033, 0.7253]$ & $[0.6960, 0.7316]$ & $[0.7550, 0.7590]$ & $[0.7507, 0.7628]$ \\
MLP, pretrained & $[0.7826, 0.7845]$ & $[0.7769, 0.7905]$ & $[0.7914, 0.7919]$ & $[0.7877, 0.7955]$ \\
MLP, scratch & $[0.7752, 0.7764]$ & $[0.7689, 0.7825]$ & $[0.7893, 0.7902]$ & $[0.7854, 0.7937]$ \\
Raw inputs & $[0.7396, 0.7412]$ & $[0.7334, 0.7482]$ & $[0.7716, 0.7744]$ & $[0.7677, 0.7779]$ \\
\hline
\multicolumn{5}{l}{Test}\\
DETR, pretrained & $[0.7962, 0.8006]$ & $[0.7906, 0.8061]$ & $[0.7962, 0.8010]$ & $[0.7925, 0.8045]$ \\
DETR, scratch & $[0.7073, 0.7313]$ & $[0.7004, 0.7387]$ & $[0.7578, 0.7613]$ & $[0.7534, 0.7652]$ \\
MLP, pretrained & $[0.7845, 0.7855]$ & $[0.7785, 0.7912]$ & $[0.7930, 0.7942]$ & $[0.7891, 0.7980]$ \\
MLP, scratch & $[0.7784, 0.7787]$ & $[0.7723, 0.7851]$ & $[0.7911, 0.7916]$ & $[0.7874, 0.7954]$ \\
Raw inputs & $[0.7446, 0.7464]$ & $[0.7382, 0.7533]$ & $[0.7747, 0.7775]$ & $[0.7705, 0.7814]$ \\
\end{tabular}
\end{ruledtabular}
\end{table}\endgroup

The ordering of the five mean AUC values on the test partition agrees with
that on validation under both weighting schemes. In particular, the central
test AUC is higher for each pretrained model than for its scratch counterpart
at each of the three seeds. The event envelopes and seed ranges describe the individual configurations.

We also repeat the transfer study with backbones from 40-epoch pretraining runs
at the same three seeds. The primary DETR model kept every input group active
during pretraining and transfer, while the additional DETR model masked empty
padded groups. In events with two or three jets, 13 or 12 of the 17 groups are
empty, corresponding to 104 or 96 coordinates before normalization. Compared
with the primary backbones, the additional ones change best-checkpoint weighted
AUC by $+0.0019$ for DETR and $-0.0013$ for MLP. Their paired 95\% seed-level
intervals are $[-0.0072, 0.0111]$ and $[-0.0038, 0.0012]$, respectively. At
the final downstream training checkpoint, the changes are $+0.0021$ for DETR
and $-0.0021$ for MLP, with intervals of $[-0.0078, 0.0120]$ and
$[-0.0054, 0.0012]$. All four intervals include zero. A separate DETR study compared both padding rules at each pretraining horizon. The
rule was applied during pretraining and transfer, and each horizon used its own
learning-rate schedule. The revised padding rule gave higher AUC in most comparisons.
The changes with pretraining horizon had both signs.

\section{Limitations}\label{sec:limitations}
The complete MLP and DETR setups in Sec.~\ref{sec:pretraining-results} were each
repeated with three seeds. The six checkpoints were evaluated on the first $100\,000$
entries of the recovered partition used for checkpoint selection. Only accuracy ratios were retained for the historical tables. Their nominal binomial
uncertainties use reconstructed counts and assume independent slot predictions,
although entries can repeat and slots within an event can be correlated. For the fixed
checkpoints on the recovered sample, Table~\ref{tab:source-cluster} gives paired
differences with pointwise source-cluster intervals. The complete setups differ in
parameter count, loss function, learning-rate schedule, and selected epoch.

The same validation sample selected checkpoints and supplied the reported
metrics, and normalization was computed before the pretraining split. These
metrics are therefore not an independent test on previously unused events.
Four decimal places reflect stored point estimates, not established precision.
The repeats used the original normalization and checkpoint selection procedure.

The recovered-prefix evaluation does not establish the lineage of the original
sample or historical raw-output equivalence beyond the checked 1024-entry
prefix. After residual HLR discrepancies were observed, its acceptance criterion
was explicitly narrowed to correctness of the new evaluation. The cause of
31 residual MLP HLR mean-squared-error differences remains unknown; no
numerical tolerance or pointwise historical bound is inferred. Its bootstrap
intervals do not quantify this discrepancy or establish a causal architecture
effect.

The original FCNC comparison used three training seeds. Its validation AUC values come from the
sample used for checkpoint selection, while the test values describe the 15 selected
classifiers on a separate partition. Event-resampling intervals are conditional on the saved
models. Seed ranges and event envelopes are not combined confidence intervals for variation
over both events and training, and they do not establish differences between architectures.

\section{Summary}\label{sec:conclusion}
A shared reconstruction task was used to pretrain existing MLP and DETR
architectures on simulated top quark events before a downstream transfer
study. On the common validation sample, both complete setups classified top
quarks in occupied target slots with accuracies above 0.81, while their
assigned-only accuracies for jets from hadronic $W$ decays remained below
0.14. Neither setup led on every kinematic measure, and correlations for a
transverse mass formed from generator-level $W$ daughters were 0.23--0.24.

For FCNC classification, MLP and DETR variants pretrained with a matched objective and budget
were compared with same-architecture scratch models and a raw-input classifier. Each pretrained
variant reached a higher mean validation AUC than its scratch counterpart. The raw-input
classifier lay between scratch DETR and the other three configurations under both weighting
schemes. The same ordering of mean AUC values is observed on a separate test partition for the
15 selected classifiers. Both AUC measures were also higher with pretraining for each architecture under the
common downstream schedule.

\begin{samepage}
\begingroup\footnotesize\sloppy\noindent\textbf{Data and code availability.}
A public demonstration of MLP and DETR reconstruction is available at
\url{https://github.com/emil2001/top-quark-universal-nets}.
The package contains corrected implementations and excludes FCNC classifiers and trained weights.
Its example settings do not reproduce the reported results.
The code, derived datasets, and archived training outputs supporting this study are available
from the corresponding author upon reasonable request.\par\endgroup
\end{samepage}

\section*{FUNDING}
This study was conducted within the scientific program of the National Center for Physics and
Mathematics, section \#5 «Particle Physics and Cosmology». Stage 2026--2027.

\section*{CONFLICT OF INTEREST}
The authors of this work declare that they have no conflicts of interest.

\end{document}